\documentclass[10pt]{iopart}
\usepackage[utf8]{inputenc}
\usepackage{graphicx}
\usepackage{hyperref}
\usepackage[super,square]{natbib}
\usepackage[toc,page]{appendix}
\usepackage{listings}
\usepackage{color}
\expandafter\let\csname equation*\endcsname\relax
\expandafter\let\csname endequation*\endcsname\relax
\usepackage{amsmath}

\usepackage{grffile}

\definecolor{blue}{RGB}{0,0,255}
\definecolor{red}{RGB}{160,0,0}
\definecolor{green}{RGB}{0,150,0}
\definecolor{gray}{RGB}{128,128,128}

\definecolor{codegreen}{rgb}{0,0.6,0}
\definecolor{codegray}{rgb}{0.5,0.5,0.5}
\definecolor{codepurple}{rgb}{0.58,0,0.82}
\definecolor{backcolour}{rgb}{0.95,0.95,0.95}
\usepackage{float}
\usepackage{array}
\usepackage{tabularx}
\usepackage{caption}
\usepackage{subcaption}

\usepackage{iopams}

\begin{document}
\bibliographystyle{unsrt}

\title[Space and time coherence: {m$^2$DDM}]{An approach to characterise dynamics and extract space and time coherence without object tracking or identification, the example of flocking: {m$^2$DDM}}

\author{Finn Dawson, Oscar de Wit, Joseph Hansell, Alessandro  D'Attanasio, Francesca Di Cecio, and Pietro  Cicuta}

\address{Cavendish Laboratory, University of Cambridge, Cambridge CB3 0HE, U.K.}
\ead{pc245@cam.ac.uk}
\vspace{10pt}

\begin{abstract}
Processing a video stream  by Differential Dynamic Microscopy (DDM) allows to recover the intermediate scattering function, which provides  a basic characterisation  of  the dynamics in a sample.
%%
%
%Although rapidly developing, the DDM literature has so far been limited to the microscopic world, despite DDM being equally applicable to macroscopic systems. The aim of this %work was therefore to establish a proof of concept for the use of DDM in studying complex systems outside of the microscopy field.
A previous extension of DDM, multi-DDM, probed the dynamics as a function of the sample `volume' and was shown to extract the lengthscale of dynamical coherence. It worked well on systems where the dynamical agents have a reference position, such as motile cilia oscillators. However, as shown here, one needs to move beyond multi-DDM to characterise coherence lengths in the context of moving agents.
We develop a further extension of DDM, multi-multi-DDM (m$^2$DDM), demonstrating that it can  extract flock size (the characteristic size of regions that have persistent direction of motion). m$^2$DDM is based on the idea that one needs to  calculate the intermediate scattering function systematically across subsets of both the sample area (`tiles' of the image frames) and of the length of averaging time. The latter is a new concept for DDM, which we refer to as `episode' within the full video `movie'.   Within each tile and episode, the degree of flocking is assessed by analysing the directional anisotropy of motion.        m$^2$DDM demonstrates the power of this analysis pipeline on synthetic data showing flocking:
%This is done by analysing the outputs of simulations of active interacting particles, somewhat comparable to flocking birds, with the ultimate goal of characterising flocks. It is shown that
Flock size is recovered in a process  free of user intervention,  segmentation or other image processing. We discuss the use of both autoencoders and direct features in re-extracting model parameters from  m$^2$DDM output. We validate here the approach with simulated data, and propose that m$^2$DDM will be an extremely powerful data reduction approach to video, unbiased and preserving the physics of the dynamics.
\end{abstract}

%\maketitle

%\tableofcontents

\ioptwocol

\section{Introduction}
\label{sec:Introduction}
%\subsection{Differential dynamic microscopy}
Differential dynamic microscopy (DDM) was introduced in 2008 by Cerbino and Trappe, initially validated on Brownian motion of colloidal particles, as a technique to identify the type of dynamics in a sample, and measure the mobility coefficients~\cite{OriginalDDM}. It has proven to be a powerful video analysis method, and has been applied to a range of samples including swimming micro-organisms, cell layers and aging gels, as reviewed in~\cite{ddmReview}. Key features of DDM are the extraction of dynamical properties of the system without user input and without feature identification; all the features are extracted via  Fourier transform (FT) analysis of differences of images. A conceptually important extension to DDM was described in 2017 with the introduction of multi-DDM~\cite{Cilia}: here it was shown  that by performing DDM on (in principle, all) subregions of the video (which we call ``tiles''),  and comparing the outputs as a function of tile size, it was possible to extract a coherence scale for the dynamics.   This was specifically useful in the study of motile cilia, which are microscopic active oscillators~\cite{Cilia}, interacting with each other via fluid flow, to identify the lengthscale of phase-locked dynamics  (i.e. a coherence length). The data reduction that occurs in the DDM algorithm has many analogies to the classical experiments of dynamic light scattering (DLS)~\cite{msdFitBook}, and indeed many experimental systems that one would explore under the optical microscope can be analysed in principle by both techniques. The DLS experiment that is analogous to  multi-DDM  would be to perform scattering on a series of scattering volumes, and to compare across the outcomes; this is a thought experiment, as it is  practically not possible on a large range of volumes.  The use of software over optics to perform FT allows much more flexibility.   This line of development is pursued in the current study.

  Motile cilia are a very special type of dynamical system, in that there is dynamics with a coherence lengthscale but each cilium is fixed in place.  Many other systems of current interest, known generically as `active matter'~\cite{activeMatterReview}, have microscopic constituents such as cells or chemically coated particles that are able to exert forces, and typically move with some persistence length, and then interactions that lead to some lengthscale of coordinated motion. Recently, alternative approaches to characterise particle dynamics without explicity using particle tracks have been developed. For example the `Countoscope'~\cite{countoscope} that uses fluctations in particle number within spatial tiles to measure dynamics of self-propelled particles: active Brownian, run and tumble, and active Ornstein-Uhlenbeck. In many such systems one thinks of `flocking', and indeed the phenomenology and some aspects of the modelling of these systems are shared well beyond the microscopic scale, bridging to the scales of actual animal flocks~\cite{Cavagna2014}.  Such systems have so far not been studied via DDM.

We report here  a new evolution of this family of algorithms, that goes  beyond both  DDM and  multi-DDM, to show that spatio-temporal coherence can be measured, and in particular the  flock size.    Whilst a quantity like the  flock size might naively look very similar to the cilia dynamics coherence length, this is not the case because the flocks move.   We show that to characterise moving flocks it is necessary to carry out multi-DDM, as in~\cite{Cilia}, but in addition one needs to systematically scan subsections of different length in the  movie (which we will call ``episodes"). Then the outputs of DDM from this two dimensional scan (over tile size and over episode length) can be compared.  This new approach is logically a multi-multi-DDM (m$^2$DDM).  In the presence of moving regions that have characteristic size (flocks), we then show that it is possible to recover the average flock size.   This approach will be useful in a wide range of active matter systems~\cite{activeMatterReview} which are being studied because of their very rich phase behaviour, from motile colloids~\cite{granick21} to tissues with migrating cells~\cite{cerbino17}.

\begin{figure}[t!]
\centering
\includegraphics[width=0.9\linewidth]{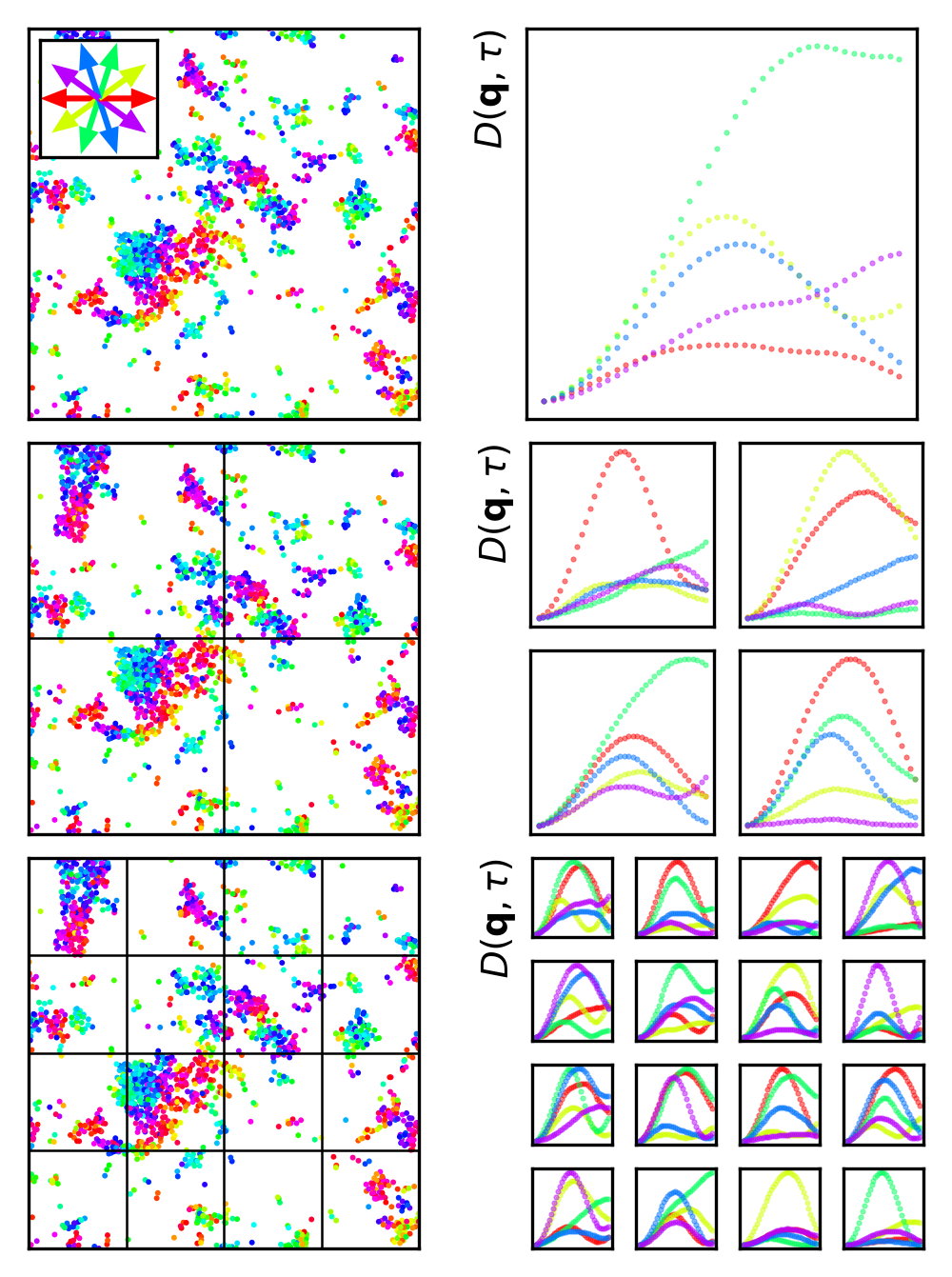}
\caption{Combining a scan of `tile' size with a scan of `episode' duration allows to characterise flock size in a sample of interacting agents with  persistent motility.  The left column shows configuration snapshots with three different tile  sizes, dividing the original frame into quadrants and then once more. The right column shows the corresponding calculated structure functions $D_{w_i, (T_{\mathrm{eps}})_j}(\mathbf{q}, \tau)$ for $T_\mathrm{eps}=50\textrm{fr},K=5,q=0.4\textrm{px}^{-1},\tau_{\max}=41 \textrm{fr}$ for each tile $i$ of size  $w$ px. Other simulation parameters in this example:  $N=2000$, $L=1200\textrm{px}$, $v=1.5\textrm{px fr}^{-1}$, $P=10\textrm{px}$, $R_i=10\textrm{px}$.  Here just the tile sizes $w=1200\textrm{px},600\textrm{px},300\textrm{px}$ are shown, in the paper the concept is extended to more sub-divisions.     Note that the windows of the structure functions do not identify exactly the particles in the  windows in the simulation, because of the use of the `periodicity trick' on each tile size, described in the text. }
\label{fig:window_ddm}
\end{figure}

\section{Extending the DDM algorithm to m$^2$DDM to characterise spatio-temporal coherence}

%\section{Background}
\label{sec:Theory}

To have a controlled environment to study the relations  between microscopic rules, an emergent dynamics, and what can be recovered algorithmically via m$^2$DDM, we perform forward simulations on the platform introduced in  the companion paper~\cite{continuum_ddm}. Examples of configuration and resulting dynamics are illustrated  in Figure~\ref{fig:window_ddm}.

 Instead of running DDM on the whole system, and, as normal, on the whole duration of a `recording',
which would give the  image structure function defined as in~\cite{ScatteringFunctions}
\begin{equation}
\label{equ:ISF}
D\left(\boldsymbol{q},\tau\right)=\left\langle\left|\tilde{\rho}\left(\boldsymbol{q},t+\tau\right)-\tilde{\rho}\left(\boldsymbol{q},t\right)\right|^2\right\rangle_t,
\end{equation}
we define `tiles' in space (as in multiDDM~\cite{Cilia}) and `episodes' in time (new concept here), and we perform DDM within tiles and within episodes, giving a set of
\begin{eqnarray}
&&D_{w,T_{\mathrm{eps}}}\left(\boldsymbol{q},\tau\right)=\frac{1}{T_{\mathrm{eps}}}\int_0^{T_{\mathrm{eps}}} |\hat{\rho}\left(\boldsymbol{q},s+\tau\right)-\hat{\rho}\left(\boldsymbol{q},s\right)|^2 ds= \nonumber \\
&&\left\langle  |\hat{\rho}\left(\boldsymbol{q},s+\tau\right)-\hat{\rho}\left(\boldsymbol{q},s\right)|^2\right\rangle_{T_{\mathrm{eps}}}
\end{eqnarray}
function of tile size and episode length.
 In these equations  $\boldsymbol{q}$ is a wave vector, $\tau$ is a time delay, the angle brackets indicate a time average, and the overtilde denotes that a Fourier transform has been performed on the particle density $\rho$.    Note that the largest tile size $w$ is the full frame, of which there is only one, but that as $w$ is chosen smaller and smaller (typically we divide by 2, progressively  into smaller  quadrants, see Figure~\ref{fig:window_ddm}) then there are more and more non-overlapping tiles in each frame, and these are analysed in parallel, so that in general there are multiple  $D_{w,T_{\mathrm{eps}}}$ for each $w$.  Note also that choosing to average the dynamics over selected periods $T_{\mathrm{eps}}$, then studying how the result varies scanning $T_{\mathrm{eps}}$, is the main new principle presented here.   It is by combining the coherence in space (measured by scanning $w$) with the coherence in time (measured by scanning $T_{\mathrm{eps}}$) that one can hope to characterise a system that is jointly evolving over both those dimensions.

In the same way that working with smaller and smaller tiles reduces the range of wave-vectors that can be studied (the longer wavelengths are not present is small tiles) now  reducing the length of the episode sets a natural ceiling to the longest delay times,  as we need $\tau<T_{\mathrm{eps}}$.

 %An important thing to note about the above equations is that the functions involved are naturally  continuous in space and time. However in experiments the input of the DDM %algorithm is typically a video, which is composed of a set of pixel brightnesses for a discrete set of positions, and frames at discrete times. In this case  %$\rho\left(\boldsymbol{x},t\right)$ is the video data, where $\boldsymbol{x}$ is discrete and represents the pixel position, and $t$ is a frame number. Everything in this %subsection then remains valid as long as the Fourier transform is a two-dimensional, discrete image transform. This additionally restricts $\boldsymbol{q}$ to a discrete set of %wave vectors corresponding to the discrete spatial frequencies  of the image transform output, and $\tau$ is limited to be an integer (number of frames in frame intervals).

As detailed in [ref companion paper], in computational simulations where the particle density is $\rho\left(\boldsymbol{x},t\right)=\sum_i{\delta\left(\boldsymbol{x}-\boldsymbol{x}_i\left(t\right)\right)}$, and the $N$ particles are at the position of the delta functions,  we expect  the image structure function to have the form
\begin{equation}
\label{equ:4}
D\left(\boldsymbol{q},\tau\right)=2N\left[1-f\left(\boldsymbol{q},\tau\right)\right].
\end{equation}
where $f$ is the intermediate scattering function (ISF). \\

\begin{figure*}[t!]
\centering

\begin{minipage}{0.48\textwidth}
    \begin{subfigure}{\linewidth}
    \centering
    \includegraphics[width=\linewidth]{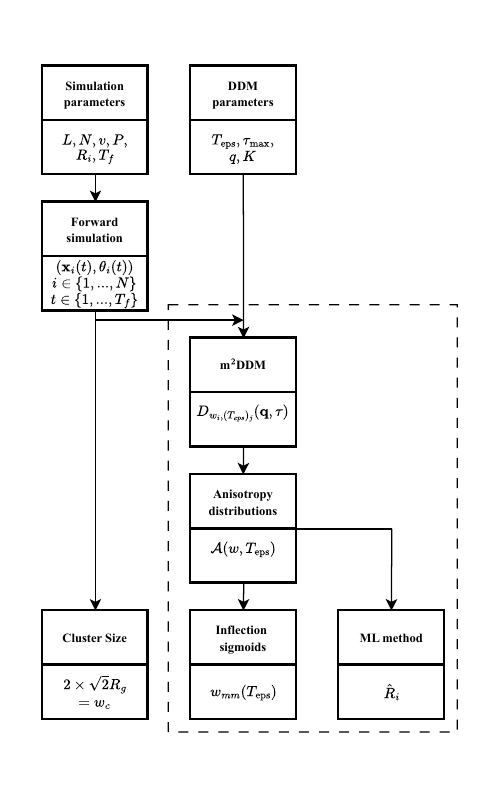}
    \caption{\label{fig:mmpipeline}Simulation and m$^2$DDM pipeline, parameter definitions are included in Figure~\ref{fig:mmparameters}. On the top we see the input parameters for the simulation and the DDM method. Below this we see the simulation and its type of output: positions and angles for each particle $i\in[N]$ and at each timestep of the simulation $t\in[T_f]$. %\deleted{Next we see on the left the typical decay length of the order parameter $\langle \cos(\theta_k-\theta_\ell)\rangle$, by calculating the order parameter for particles with a given particle separation $r_j\leq |x_k-x_\ell|<r_{j+1}$, where the $r_j$'s range over a set that corresponds to a discretisation of the interval from 0 to the maximum particle separation}
     Next we use the adjacency method described in~\cite{continuum_ddm} to find the cluster size $w_c$ of the flocks. This provides an independent measurement of flock size to validate the m$^2$DDM approach. The additional analysis introduced in this paper, building on~\cite{continuum_ddm}, is highlighted by the dotted outline on the right hand side: the m$^2$DDM method. }
     \end{subfigure}
\end{minipage}%
\hfill
\begin{minipage}{0.48\textwidth}
    \begin{subfigure}{\linewidth}
    \centering
    \begin{tabular}{| p{0.25\linewidth} | p{0.6\linewidth}|}
         \hline
         \textbf{Parameter} & \textbf{Description}\\
         \hline
         $L$ & The frame size length ($\textrm{px}$).   \\
        \hline
        $N$ & The number of simulated particles.   \\
        \hline
        $v$ & The speed of the particles ($\textrm{px} \cdot \textrm{fr}^{-1}$).   \\
        \hline
        $P$ & The persistence length ($\textrm{px}$).   \\
        \hline
        $R_i$ & The interaction range ($\textrm{px}$).   \\
        \hline
        $T_f$ & The number of frames.   \\
        \hline
        \hline
        $\tau_{\mathrm{max}}$ & The number of frame shifts used for DDM.   \\
        \hline
        $q$ & The Fourier wavelength used for DDM ($\textrm{px}$).   \\
        \hline
        $K$ & The number of Fourier wave--directions used in DDM.   \\
        \hline
        \hline
        $w$  \,\,(*) & The size for each DDM tile.  \\
        \hline
        $T_{\mathrm{eps}}$  \,\,(*) & The number of frames used for averaging in DDM.   \\
        \hline
        \hline
        $\mathcal{A}(w, T_{\mathrm{eps}})$ \,\,(*)& The anisotropy measure derived from structure functions.   \\
        \hline
        $H(w, T_{\mathrm{eps}})$ \,\,(*)& The flock heat derived from $\mathcal{A}$ distributions.   \\
        \hline
        \hline
        $w_c$ \,\,  & The cluster size definition of flock size($\textrm{px}$).   \\
        \hline
        $w_{mm}$   \,\,(*)  & The typical inflection window size for the heatmaps of flock heat $H(w, T_{\mathrm{eps}})$. \\
        \hline
        $\hat{R}_i$   \,\,(*)  & The predicted interaction radius from the convolutional autoencoder to regressor framework. \\
        \hline
    \end{tabular}
    \caption{\label{fig:mmparameters}Parameter definitions, asterisks denote parameters not present in the companion paper~\cite{continuum_ddm}, the rest are shared. The table sections describe, from top to bottom, the: simulation, `simple' DDM, m$^2$DDM extension, m$^2$DDM signals, and finally the three measures of flock size.}
\end{subfigure}
\end{minipage}

\caption{\label{fig:mm_method_and_params}The m$^{2}$DDM method on the left~\ref{fig:mmpipeline}, with the relevant parameter definitions on the right~\ref{fig:mmparameters}}
\end{figure*}

 In~\cite{continuum_ddm}, it was explained that an efficient way to run `forward' simulations, and to process  the data via DDM, is to let particles explore a continuum that is unbounded (i.e. not in a finite simulation box). This position array is used to carry out the Fourier transforms. Alongside,   a mapping of these positions that considered periodic boundary conditions was maintained,  in order to achieve a `box' of finite density and with the correct relative positions between objects, so that  interaction forces  could be calculated.    Now in this paper where we deploy tiling, this concept needs to be extended: there is again one forward simulation, unbounded.  Then a mapping of this with periodic boundary conditions on the largest frame.  This allows now not just the calculation of interactions, but for each distinct tile to `know' the indexes of the particles that belong in the tile, and carry out Fourier transforms on that selection from the total.      The identification of which particles belong to each tile is also a function of the time, hence varies with the choice of ${T_{\mathrm{eps}}}$. The simulation and data processing in this paper are presented schematically in Figure~\ref{fig:mmpipeline}.

% can therefore be obtained directly from the output of the DDM algorithm, without any fitting required in this case.

% \newpage

\begin{figure}[t!]
\centering
\includegraphics[width=1\linewidth]{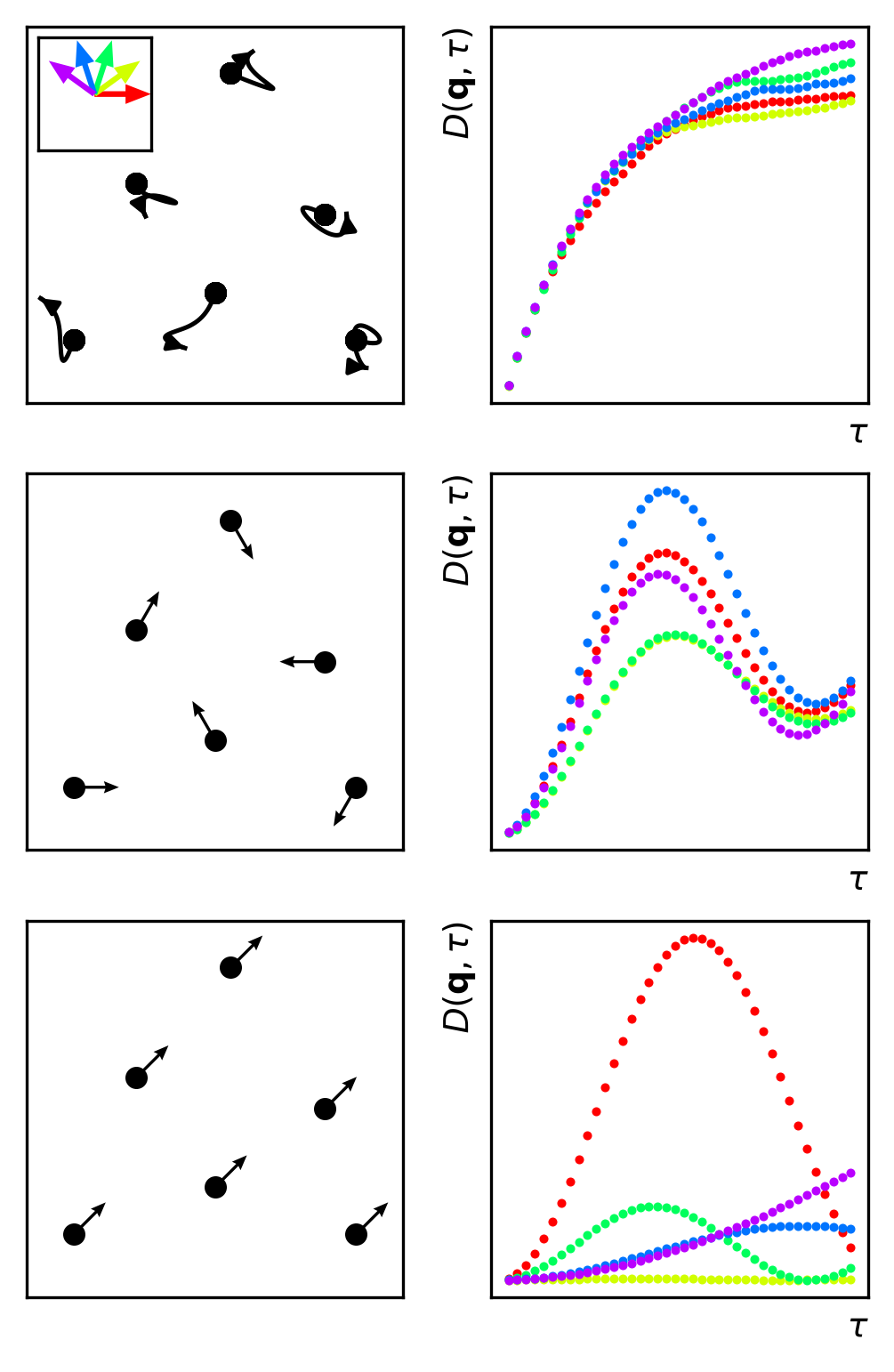}
\caption{A comparison of three types of collective motion and their analytically known structure functions $D(\boldsymbol{q},\tau)$. Left column, from top to bottom, schematics of  pure  Brownian motion, uniformly distributed speeds on a circle for a fixed speed, and all-aligned  ballistic motion. Right column: the corresponding structure functions associated to the panels on the left. See Equations~(\ref{equ:MSDfitting},\ref{equ:J0},\ref{equ:cos}).}
\label{fig:ballisticvsbrownian}
\end{figure}

\section{Outcomes of m$^2$DDM in relation to motile agents}

\subsection{Analytical expressions for extreme cases}
There are extreme cases of motility for which the ISF is known analytically. For generic processes with Gaussian statistics, the ISF has the form~\cite{msdFitBook}\cite{msdFitArticle}
\begin{equation}
\label{equ:MSDfitting}
f\left(q,\tau\right)=e^{-\frac{q^2\langle\boldsymbol{x}^2(\tau)\rangle}{4}},
\end{equation}
where $\langle\boldsymbol{x}^2(\tau)\rangle$ is the mean squared displacement of particles in time $\tau$. If the general form of $\langle\boldsymbol{x}^2(\tau)\rangle$ is known, then this can be used to fit unknown parameters such as diffusion coefficients, persistence lengths or speeds.
For directionally persistent motion, if the speeds are uniformly distributed on a sphere of radius $v_0$, then the ISF is
\begin{equation}
\label{equ:sinc}
f\left(q,\tau\right)=\mathrm{sinc}\left(q v_0 \tau\right),
\end{equation}
If the speeds are uniformly distributed on a circle of radius $v_0$, then the ISF function is
\begin{equation}
\label{equ:J0}
f\left(q,\tau\right)=\mathrm{J_0}\left(q v_0 \tau\right),
\end{equation}
and if the speeds are all distributed in the direction of one velocity $\boldsymbol{v}_0$, then the ISF is
\begin{equation}
\label{equ:cos}
f\left(\boldsymbol{q},\tau\right)=\cos\left(\boldsymbol{q}\cdot \boldsymbol{v}_0 \tau\right).
\end{equation}

The equations (\ref{equ:MSDfitting},\ref{equ:J0},\ref{equ:cos}) hint that there should be a way of distinguishing between flocks and non--flocks in the broad class of Vicsek models, as illustrated in  Figure~\ref{fig:ballisticvsbrownian}.   That is, windows with flocks will give a different DDM signal compared to windows with non--flocks (a mixture of directions, or of Brownian particles). In general, tiles will contain a mixture of particles and the structure functions will be some  interpolation between the two extreme cases of  DDM signal (Gaussian--like or cos--like, with $J_0$ or sinc--like in between).

However, a big complication is that the flocks move. This causes two issues.   Firstly, there is a cut-off maximum delay time that can be considered, which is the time taken for particles to cross the tile.   A problem analogous to this was already considered in DDM, as it shows up in microscopy as an issue with particles diffusing out of the focal depth~\cite{Cerbino12}, or field of view. The latter has been shown to be mitigated by applying a spatial windowing filter to images~\cite{ddm_spatial_windowing}. The more interesting second issue with motility and flocking is that the flock itself, of finite size,  could enter (or exit) a given tile.  A small tile, `buried' deep inside a large flock,   will show flock-signal up to large delay times, since both images in any of the  DDM pairs will be of the flock.   But large enough tiles will contain cases where the flock enters (or exits) the tile, thus the time average in the DDM will pick up a mix of flock, no-flock, and edge cases.  The episode averaging time $T_{\mathrm{eps}}$ plays a crucial role on this second issue:   if we could average over only a very short time, we would not see this mixture of flock and no-flock due to the flock transit in/out of the tile; viceversa a very long $T_{\mathrm{eps}}$ guarantees that the average will extend to outside the flock, unless the flock spans the entire system size. Eventually, we fixed the wavenumber to 0.4\,px$^{-1}$.

\begin{figure}[t!]
\centering
\includegraphics[width=1\linewidth]{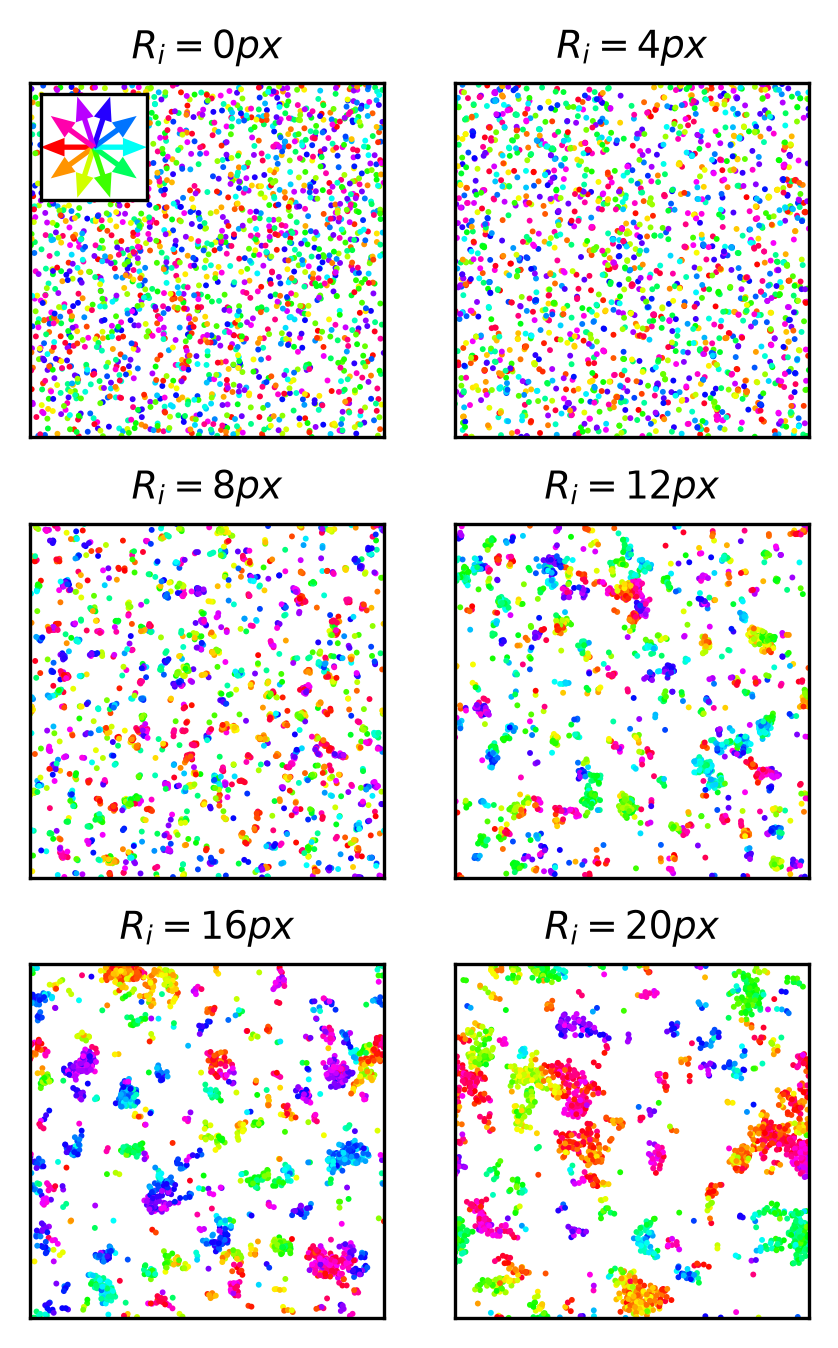}
    \caption{Snapshot of simulations varying the interaction parameter  $R_i$. Particles are colour coded for direction of motion, illustrating the emergence of flocks as clusters of aligned motion as  $R_i$ increases.  Fixed parameters: $N=2000$, $L=1200\textrm{px}$, $v=0.5\textrm{px fr}^{-1}$, $P=10\textrm{px}$. \label{fig:simsR} }
\end{figure}

\begin{figure}[t!]
\centering
\includegraphics[width=1\linewidth]{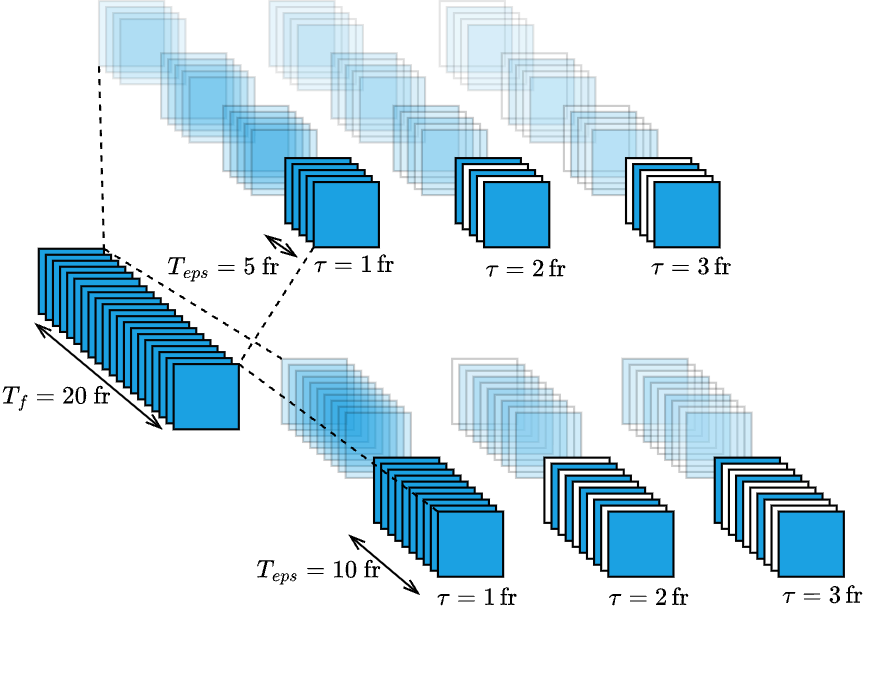}
\caption{Cartoon explaining different averaging times for the the resultant structure function $D(\boldsymbol{q},\tau)$ for episodes of length $T_{\mathrm{eps}} \textrm{ fr}$ and delays of $\tau \textrm{ fr}$. Note that only one set of possible delays is shown here, in practice \textit{all} possible frame pairs are used for a given delay time $\tau$.  \label{fig:teps}   }

\end{figure}

\subsection{Processing DDM signals of flocking  within each tile size}
As hinted at in the previous subsection, each tile  will have a different DDM signal (also in combination with the episode span) depending on the fraction of particles that are in  `flock' as opposed to not-flocked. In Figure~\ref{fig:window_ddm},  examples of DDM signals from simulations  are shown for three different tile sizes.     As can be seen in this figure, changing the tile  size allows to pick up a change in signal type. That is, if the window is  large and  the flocks are small the signal is either what we would associate with  Brownian, or sinc--like as isotropic ballistic.    Then, `zooming in' to smaller tile sizes  allows to pick up flocks with very sinc--like signals, tending to    cos--like if the directions are all aligned.
%When we zoom in too much, we get very small signals (few particles) and again more Gaussian--like curves.

Using different tile  sizes should allow for picking up a transition length at which the interaction parameter $R_i$ starts playing a role.      We  test this by performing simulations and  m$^2$DDM analysis varying the   interaction parameter $R_i$, and independently assessing the flock sizes at each condition.   Increasing $R_i$ causes a transition from `gas' to flocking, with progressively larger flocks, as shown in Figure~\ref{fig:simsR}.

\begin{figure}[t!]
    \centering
    \begin{subfigure}[b]{1\linewidth}
        \centering
        \includegraphics[width=\textwidth]{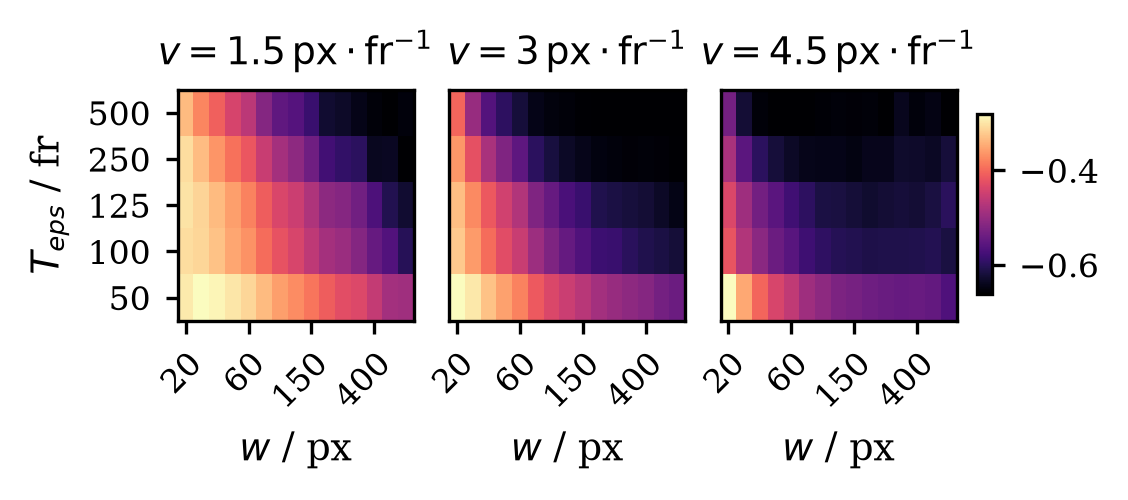}
        \caption{Flock heats varying speed $v$.}
        \label{fig:heats_vary_v}
    \end{subfigure}
    \begin{subfigure}[b]{1\linewidth}
        \centering
        \includegraphics[width=\textwidth]{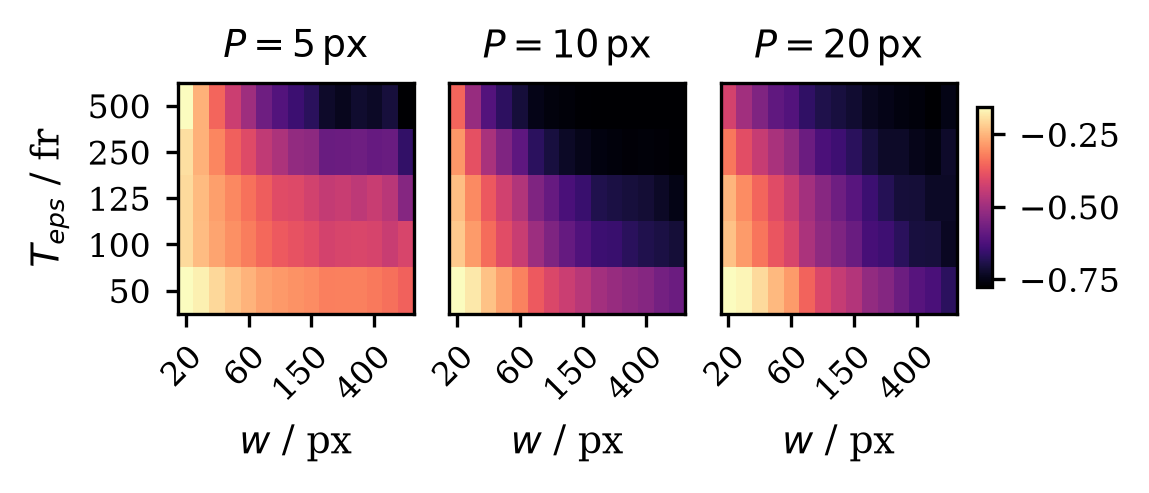}
        \caption{Flock heats varying persistence length $P$.}
        \label{fig:heats_vary_P}
    \end{subfigure}
    \begin{subfigure}[b]{1\linewidth}
        \centering
        \includegraphics[width=\textwidth]{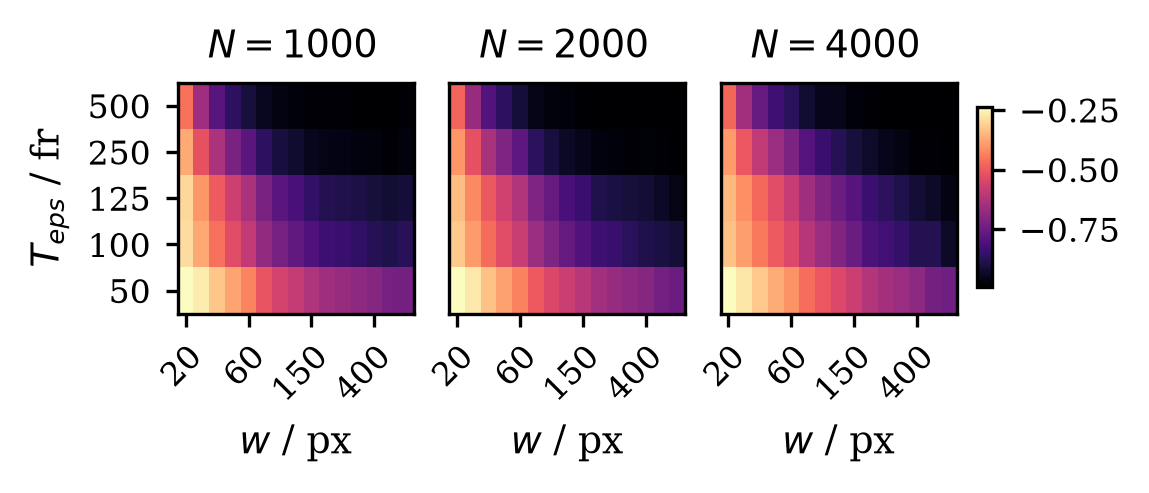}
        \caption{Flock heats varying particle number $N$.}
        \label{fig:heats_vary_N}
    \end{subfigure}
    \begin{subfigure}[b]{1\linewidth}
        \centering
        \includegraphics[width=\textwidth]{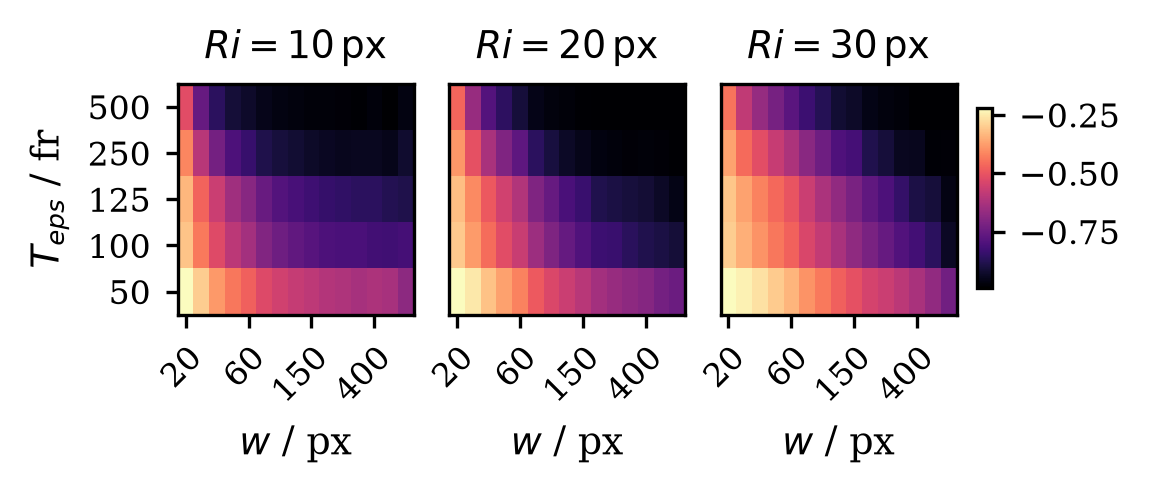}
        \caption{Flock heats varying interaction radius $R_i$.}
        \label{fig:heats_vary_Ri}
    \end{subfigure}
    \caption{Flock heat taken here as the mean anisotropy $H(w, T_{\mathrm{eps}})=\bar{\mathcal{A}}(w, T_{\mathrm{eps}})$. As each of $v$, $P$, $N$, or $R_i$ is varied, the other three are fixed at $v=3\textrm{px}\textrm{ fr}^{-1}$, $P=10\textrm{px}$, $N=2000$, and $R_i=20\textrm{ px}$. Heatmaps are based on the data for 1 simulation. Remaining parameters: $L=1200\textrm{px}$, $K=30$, and $q=0.4\textrm{px}^{-1}$.}
    \label{fig:example_heats}
\end{figure}

\subsection{The role of  episode duration  $T_{\mathrm{eps}}$}
In addition to scanning the tile  sizes, the m$^2$DDM method also includes varying the time-averaging times. That is,  different episode durations, $T_{\mathrm{eps}}$, are considered.   Smaller episode durations allow to pick up more ideal (pure, extreme) flocking--like behaviour, whereas for episode duration very long the observed average particle tracks would mostly be Gaussian and have no flocking--like fingerprints. Figure~\ref{fig:teps} shows how a different $T_{\mathrm{eps}}$ is implemented,  in that different frames are used, and also  how the time--shifts $\tau$  enters in  the choice of frames.

\subsection{How to assign a `flock level'}
Within each tile and episode, the  structure function $D(\boldsymbol{q}, \tau)$ can be assessed for each different planar direction in $\boldsymbol{q}$.
 Directions with more  Brownian, uncorrelated,  motion have the typical monotonic exponential relaxation structure function, whereas directions with ballistic, correlated motion, show  the more oscillating structure function.    A tile/episode that contains mostly Brownian motion will also be very directionally isotropic, whereas a tile/episode that contains an ideal flock will be very anisotropic.     This anisotropy offers a robust way to quantify the degree of flock in a given tile/episode.

A good  way of identifying anisotropy is obtained not by trying to fit the data for each direction in  $D(\boldsymbol{q}, \tau)$  (which is not straightforward for mixed cases),  but rather by making a metric that assesses the directional anisotropy.

To achieve this, we track how the position of the first maxima in the structure function, $\tau^*$ varies with Fourier angle $\theta$. For perfectly isotropic signals $\tau^*(\theta)$ is constant: $\tau^*_{iso}(\theta) = a$. Whereas the  perfectly anisotropic signal arising from a ballistic flock takes the form $\tau^*_{flock}(\theta) = a \sec(\theta - \theta_{flock})$.

Here, a dimensionless anisotropy value $\mathcal{A}$ is calculated for each tile and episode by assessing how well the measured structure function first maxima $\tau^*(\theta)$ fit a flock model over an isotropic one. A variety of choices are possible, we tested many and settled for defining:
\begin{equation}
\label{equ:aniso_def}
\mathcal{A}=\frac{\mathcal{E}_{iso}-\mathcal{E}_{flock}}{\mathcal{E}_{iso}+\mathcal{E}_{flock}},
\end{equation}
where $\mathcal{E}_{iso}$ and $\mathcal{E}_{flock}$ are the mean absolute errors for the isotropic and flock fit models respectively to the measured $\tau^*(\theta)$. Thus, a perfectly isotropic signal gives $\mathcal{A} = -1$, and a perfectly anisotropic flocking signal gives $\mathcal{A} = +1$.

\begin{figure}[t!]
    \centering
    \includegraphics[width=1\linewidth]{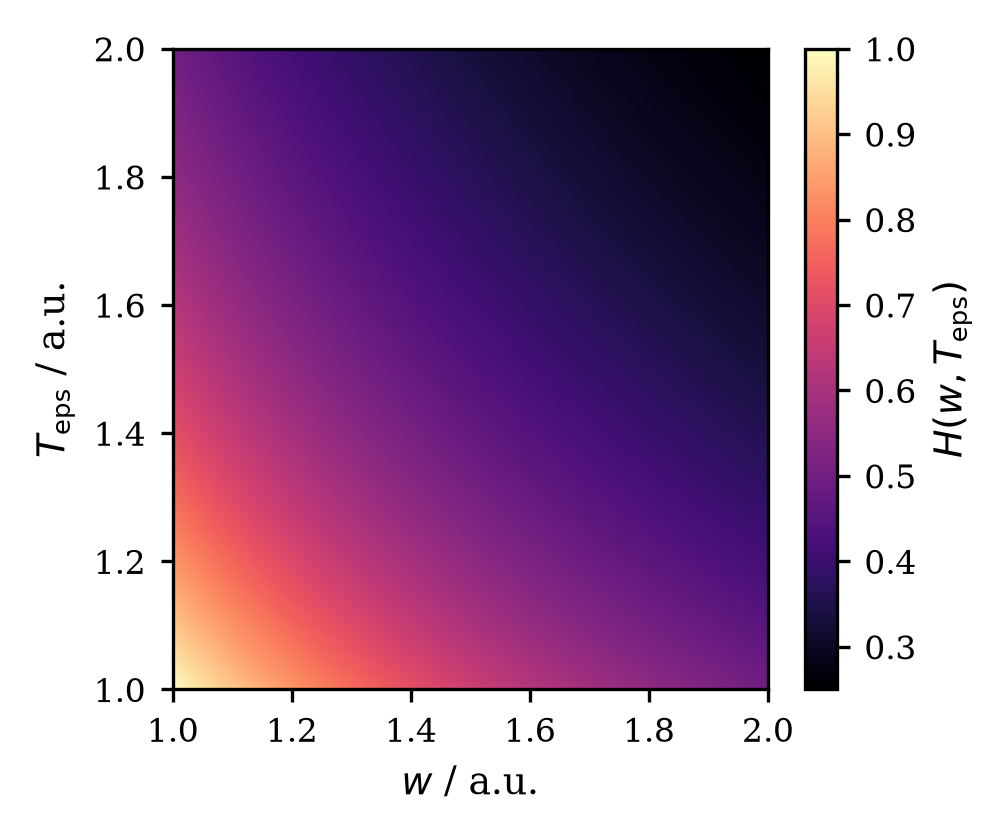}
    \caption{It is expected that small tiles and short episodes are able to detect a flocking signature, whereas larger tiles and longer episodes lose the flock signature through averaging. The heat plotted here is given by $H=(wT_{\mathrm{eps}})^{-1}$ to give a rough representation of the expected trend and is not a precise expected scaling.}
    \label{fig:expected_heats}
\end{figure}

%\subsection{Heatmaps, checkerboards}
To produce the data, a sequence of simulations is performed and the structure functions found for each tile of size $w \times w $, episode of length $T_{\mathrm{eps}}$, and wavevector $\mathbf{q}$. For the $i^\text{th}$ tile of size $w$, during the $j^\text{th}$ episode of length $T_{\mathrm{eps}}$, measured at the $k^\text{th}$ direction of wavevector $\mathbf{q}$, the structure function is given by $D_{w_i, (T_{\mathrm{eps}})_j}(\mathbf{q}_k, \tau)$.

For each $w$ and $T_{\textrm{eps}}$ let $I$ and $J$ denote the total number of tiles and episodes respectively across all simulations, with $K$ choices of  $\mathbf{q}_k$. The resulting dataset is then:
\begin{equation}\label{equ:D_dataset}
    \{D_{w_i, (T_{\mathrm{eps}})_j}(\mathbf{q}_k, \tau)\:|\: (i,j,k)\in \mathcal{I} \times \mathcal{J} \times \mathcal{K}\}
\end{equation}
where $\mathcal{I} = \{1, ..., I\}, \mathcal{J} = \{1, ..., J\}, \mathcal{K} = \{1, ..., K\}$.

Note that as $w$ and $T_{\textrm{eps}}$ vary, $K$, $q=|\mathbf{q}|$, and $\tau_{\textrm{max}}$ are fixed at $K=30$, $q =|\mathbf{q}| = 0.4\text{px}^{-1}$, and $\tau_{\textrm{max}}=41\textrm{fr}$ . Also note that $\mathbf{q} $ is discretised to take values evenly spaced on the half circle of radius $q$, and the delay $\tau \in[1,\tau_{max})$.

We then use Equation~\ref{equ:aniso_def} to collapse the set of~\ref{equ:D_dataset} over $k$ and $\tau$ to a scalar, dimensionless measure of anisotropy, $\mathcal{A}$ :
\begin{equation}\label{equ:A_dataset}
    \{\mathcal{A}_{i,j}(w,T_{\mathrm{eps}})\:|\: (i,j)\in \mathcal{I}\times\mathcal{J}\}
\end{equation}
Finally, this large ensemble of `flock level' is used to calculate the `flock heat' $H(w, T_{\mathrm{eps}})$ by taking the mean over all instances:
\begin{equation}\label{equ:flock_heat_mean}
    H(w, T_{\mathrm{eps}}) = \frac{1}{IJ}\sum_{i=1}^I\sum_{j=1}^J\mathcal{A}_{i,j}(w, T_{\mathrm{eps}})
\end{equation}
The flock heat here corresponds to the average level of flocking that a particular  pair $(w, T_{\mathrm{eps}})$ resolves. Equation~\ref{equ:flock_heat_mean} is not the only method available to collapse the dataset~\ref{equ:A_dataset} and alternative definitions are discussed in Section~\ref{sec:diff_flock_heats}. For the remainder of this work, however, we use the definition given by Equation~\ref{equ:flock_heat_mean}.
% This `flock heat' is then the metric that can be studied as a function of the simulation parameters, and specifically one can look for signals of  its upturn  as the tile size is reduced, and the episode length shortened, to indicate the crossover into flock.

% First, we find the structure functions for each tile of size $w \times w $, each episode of length $T_{\mathrm{eps}}$ for the $i^\text{th}$ tile of size $w$ during the $j^\text{th}$ episode of length $T_{\mathrm{eps}}$, the structure functions are given by $D_{w_i, (T_{\mathrm{eps}})_j}(\mathbf{q}, \tau)$. Note that $\mathbf{q} $ is discretised to take values evenly spaced on the half circle of radius $q =|\mathbf{q}| = 0.4\text{px}^{-1}$, and the delay $\tau \in[1,\tau_{max}]$. We then collapse over $\mathbf{q}$ and $\tau$ to a scalar measuring anisotropy, $\mathcal{A}$. We then collect a distribution of $\mathcal{A}$ values for each $(w, T_{\mathrm{eps}})$ pair collated from several simulations: $\{\mathcal{A}_i\}$. These $\mathcal{A}$ distributions are then reduced to a single `flock-heat' value by taking, for example, the mean.

We thus have a single flock-heat $H(w, T_{\mathrm{eps}})$ for each spatio-temporal tiling $(w, T_{\mathrm{eps}})$; the variation of which with $w$ can be used to find $w_{mm}$ - the flock-size found from the `inflection sigmoids' method described in Section~\ref{sec:inflection_sigmoids}, or used to train a neural network to predict $R_i$ as described in Section~\ref{sec:ML_results}. The inflection point, $w_{mm}$, and the neural network prediction, $\hat{R}_i$, are then compared to the cluster size, $w_c$, and the interaction radius, $R_i$, respectively to test how well m$^2$DDM recovers flock size.

\section{Results varying the system parameters}
Having established that it seems possible to measure  space and time coherence scales with m$^2$DDM, results are presented here on the system of particles with directed motion, interacting via velocity vectors,  introduced and characterised with basic DDM in the companion paper~\cite{continuum_ddm}.  The  `flock heat' is calculated  as a function of tile size and episode length, varying one at a time the: speed (Figure~\ref{fig:heats_vary_v}); non-interacting persistence length $P$ (Figure~\ref{fig:heats_vary_P}); density via particle number $N$(\ref{fig:heats_vary_Ri}); and the interaction range (\ref{fig:heats_vary_Ri}).

In all cases, for long  episode time and large  tile (top right corner of these maps) the `flock heat' tends to -1 (perfectly isotropic), meaning the flock does not spatially nor temporally span this condition. Upon increasing interaction range, the flock heat generally increases. Increasing the density through $N$, or decreasing the persistence length through $P$ also tends to increase the flock heat. As a function of motility speed, one simply is rescaling with respect to the time (i.e. episode length) axis.

% \fcomment{The following isn't really visible in the heatmaps, move to sigmoid discussion.}
% \deleted{
% Of particular note is the behaviour that can be seen for example in Figure~\ref{fig:checker_ri246} at $R_i=6.0$\,px, and in (Figure~\ref{fig:heat_v}) at $v_0=0.25$\,px/s. In these plots, looking closely at the top left area (short episode and small tile size) one notices that the `flock heat' is not monotonically increasing as the tile shrinks and the episode shortens.   This is because although one is defining a progressively smaller spatio-temporal region, hence more coherent, there is the other limiting factor of the motility of the particles across the chosen tile.   This is a complication, and ultimately a limit in pushing the analysis to very small tiles and very short episodes.}

In general, one expects this `flock heat' to be inversely related to both the tile size and the time averaging, and indeed the heatmap in Figure~\ref{fig:expected_heats} shows this expected scaling matches well the behaviour seen in Figure~\ref{fig:example_heats}.

We now proceed to extract information from the heatmaps of flock heat $H(w, T_\mathrm{eps})$.

\begin{figure}[t!]
    \centering
    \includegraphics[width=1\linewidth]{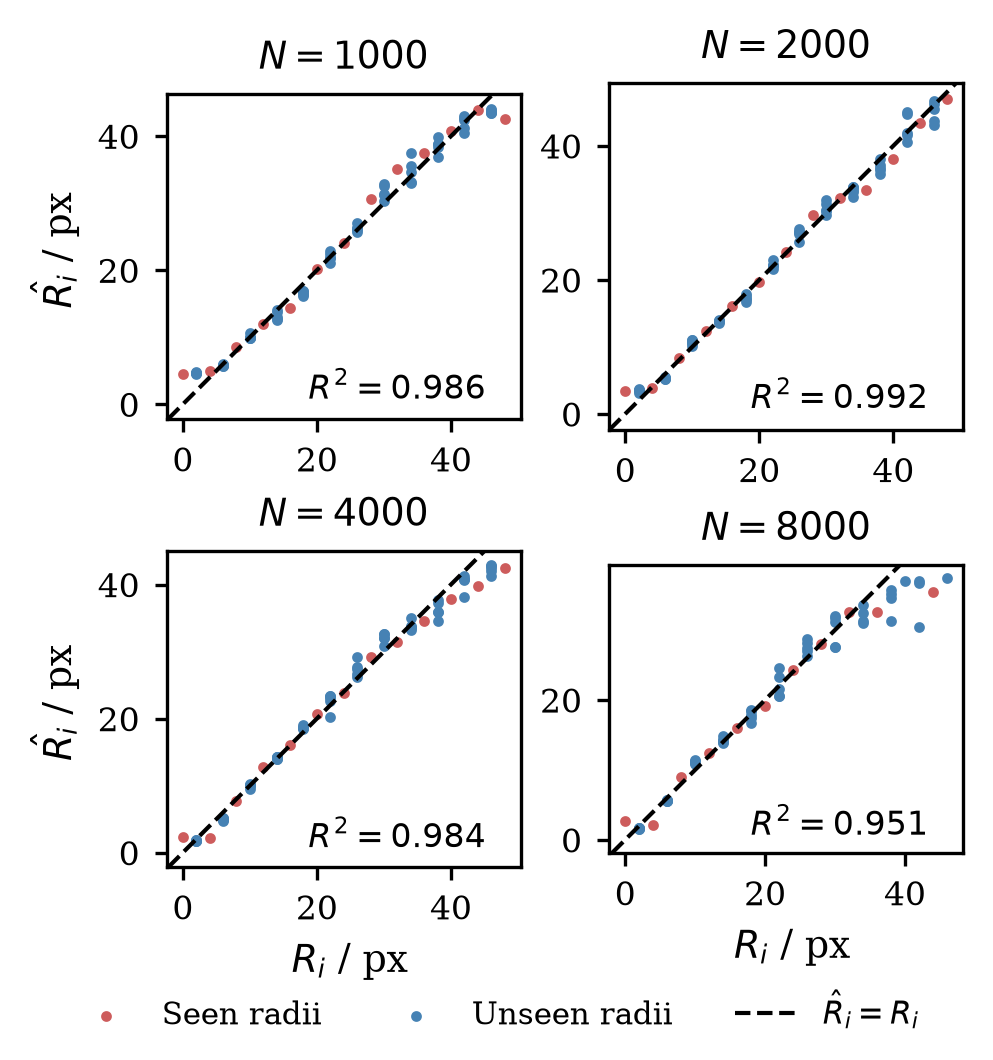}
    \caption{Predicted interaction radius, $\hat{R_i}$ from the autoencoder method described in the text. The autoencoder was trained separately for each $N$. The flock-heat used here was the mean anisotropy, $\bar{\mathcal{A}}(w, T_{\mathrm{eps}})$. Latent vector $z$ chosen to have dimension=4. Each heatmap was constructed from one simulation of $T_f=1000\textrm{ fr}$, after being allowed to reach steady-state over $T_{ss}=1000 \textrm{ fr}$. The red dots correspond to cases where a different simulation of the same interaction radius has been seen in the training data. The blue dots correspond to cases where the exact interaction radius did not appear in the training data, thus testing how well the network can interpolate $R_i$. Remaining simulation parameters: $L=1200\textrm{px}$, $P=10\textrm{px}$, $v=1.5\textrm{px fr}^{-1}$, $K=30$, and $q=0.4\textrm{px}^{-1}$.}
    \label{fig:AE_results}
\end{figure}

\subsection{Machine learning-based parameter recovery\label{sec:ML_results}}
Here we focus on recovering the interaction radius $R_i$ from the m$^2$DDM output: flock-heat  $H(w, T_{\mathrm{eps}})$. Figure~\ref{fig:example_heats} shows qualitatively how varying the simulation parameters affects the heatmap features. This motivated the use of a convolutional autoencoder to further reduce the multi-multi flock signature into a low dimension latent representation. A regressor was then trained to recover the interaction radius $R_i$ from the latent-space representation $z$. The success of this approach is clear  in Figure~\ref{fig:AE_results} for a range of particle numbers $N$.

Insight into the relationship between the latent representation and the features of the reconstructed heatmaps can be achieved by performing a series of `latent traversals'. Starting from a reference latent vector, $z=(z_1,z_2,z_3,z_4)$, each component $z_i$ is varied independently and the reslting decoded heatmap reconstruction $\hat{H}(w, T_{\textrm{eps}})$ is examined to identify dependences between latent coordinates and heatmap features. See \citep[Fig.~20.6]{Goodfellow-et-al-2016} and \citep[Fig.~7]{higgins2017betavae} for examples of such latent traversals.

\begin{figure}
    \centering
    \includegraphics[width=1\linewidth]{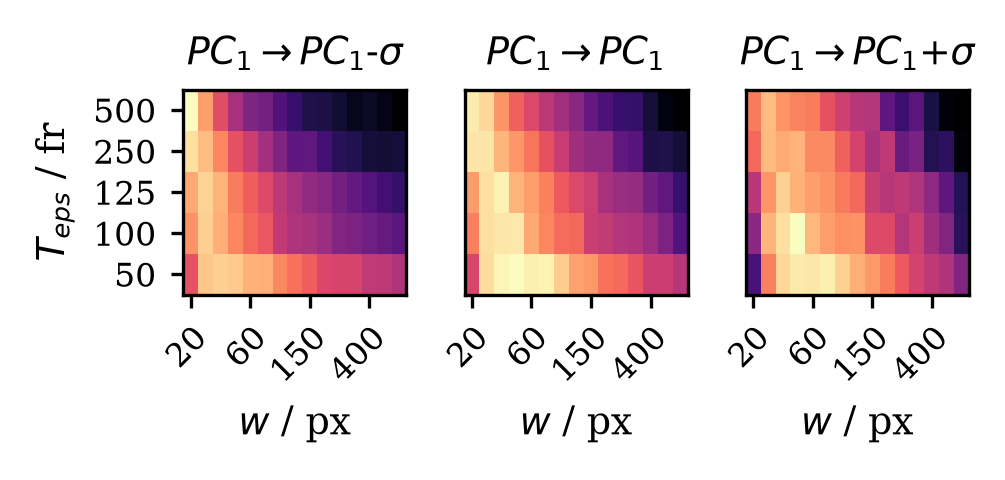}
    \caption{Effect of varying the first principal component $PC_1$ on the reconstructed heatmap. The heatmaps used to perform PCA here were the same as in the $N=2000$ panel of Figure~\ref{fig:AE_results}. An autoencoder was trained using the same architecture as in Figure~\ref{fig:AE_results}, and 4-dimension latent vectors $z$ were obtained for all heatmaps. The latent vectors were then used to to conduct PCA in the latent space, and varying $PC_1$ by one standard deviation $\sigma$ was observed to have a qualitatively similar effect as varying $R_i$, evident by the similarities between this figure and Figure~\ref{fig:heats_vary_Ri}.}
    \label{fig:PC_traversals}
\end{figure}

These traversals, together with an analysis of the pairwise covariances between latent components, revealed that the latent variables were generally correlated and that their individual effects on the reconstructed heatmaps were often difficult to disentangle. As a result, principal component analysis (PCA) was used to identify more interpretable linear combinations of latent coordinates as shown in Figure~\ref{fig:PC_traversals}. Here, the first principal component appears to capture the degree of lateral translation, in much the same way as $R_i$ does.

In this work we have shown how the interaction radius is first encoded in a heatmap via m$^2$DDM data reduction, and that a further encoding using a convolutional autoencoder to a low dimensional latent representation retains enough information to recover $R_i$~\ref{fig:AE_results}.

It is possible that a similar system with $n$ simulation input parameters (e.g. interaction radius, speed, interaction decay shape, persistence length,...), could have its simulation parameters encoded in a `minimal' $n$ dimensional latent representation, with m$^2$DDM and a convolutional neural network (CNN) carrying out the data reduction. This reflects the ultimate goal of using m$^2$DDM to recover simulation parameters.

%\subsection{Sigmoids}
\subsection{Radius extraction without Machine learning\label{sec:inflection_sigmoids}}
\begin{figure}[t!]
    \centering
    \includegraphics[width=\linewidth]{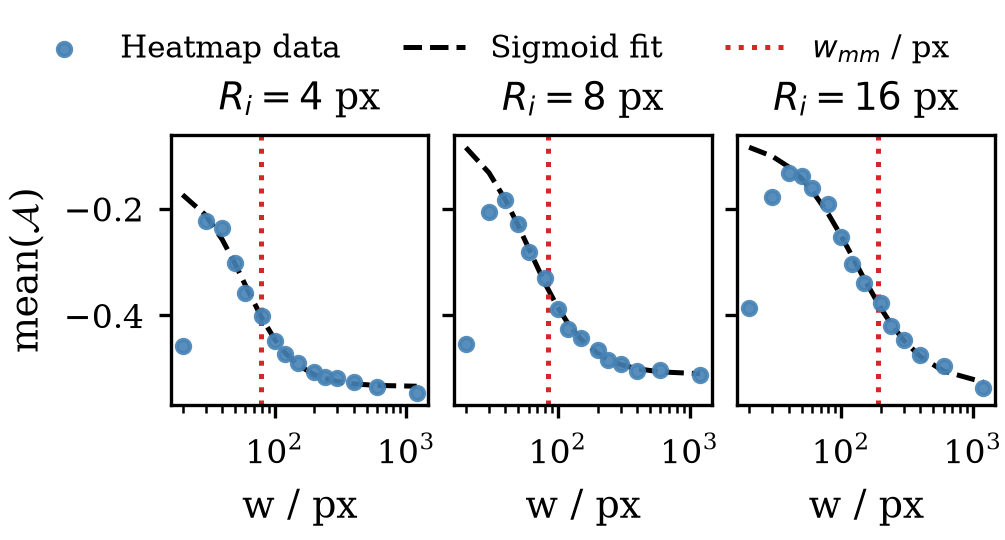}
    \caption{Fitting the flock heats in log-space for $T_{\mathrm{eps}}=50s$ for $R_i / \textrm{px}=4, 8, 16$ with fit function $\bar{\mathcal{A}}=\frac{a}{1+e^{(x-x^\ast) / k}}+c$. $a, x^*, k, c$ are fitting parameters, where $x=\log(w)$. Remaining parameters: $N=2000$, $L=1200\textrm{px}$, $v=1.5\textrm{px fr}^{-1}$, $P=10\textrm{px}$, $K=30$, $q=0.4\textrm{px}$, $\tau_{\max}=41\textrm{fr}$, 5 simulations. Multi-multi-DDM flock size taken as the inflection point $w_{mm} / \textrm{px}$.}\label{fig:heat_sig}
\end{figure}

A more direct analysis can be carried out by considering `cuts' across the `flock heat' regime maps presented above. This is shown in Figure~\ref{fig:heat_sig}:  the flock heat grows as the tile size $w$ is reduced up to a peak. For very small tiles the flock heat decreases again, this is indicative of a loss in flocking signature as we move to tiles that contain very few particles, and so flock signals are not fully resolved. We have the additional complication of particles leaving small tiles and so introducing artefacts in the DDM, this could experimentally be mitigated by spatial windowing as in~\cite{ddm_spatial_windowing}. We then seek to characterise the crossover from a large-scale isotropic signal at large tiles, to an anisotropic flock signal (the peak). We chose to fit the data to the right of the peak empirically with a sigmoidal function to extract the position where this crossover occurs, the `multi-multi flock size', $w_{mm}$.  $w_{mm}$ was taken to be the inflection point of the sigmoid fit, and grows with the interaction range, as seen in Figure~\ref{fig:heat_sig}.

\begin{figure}[t!]
    \centering
    \includegraphics[width=\linewidth]{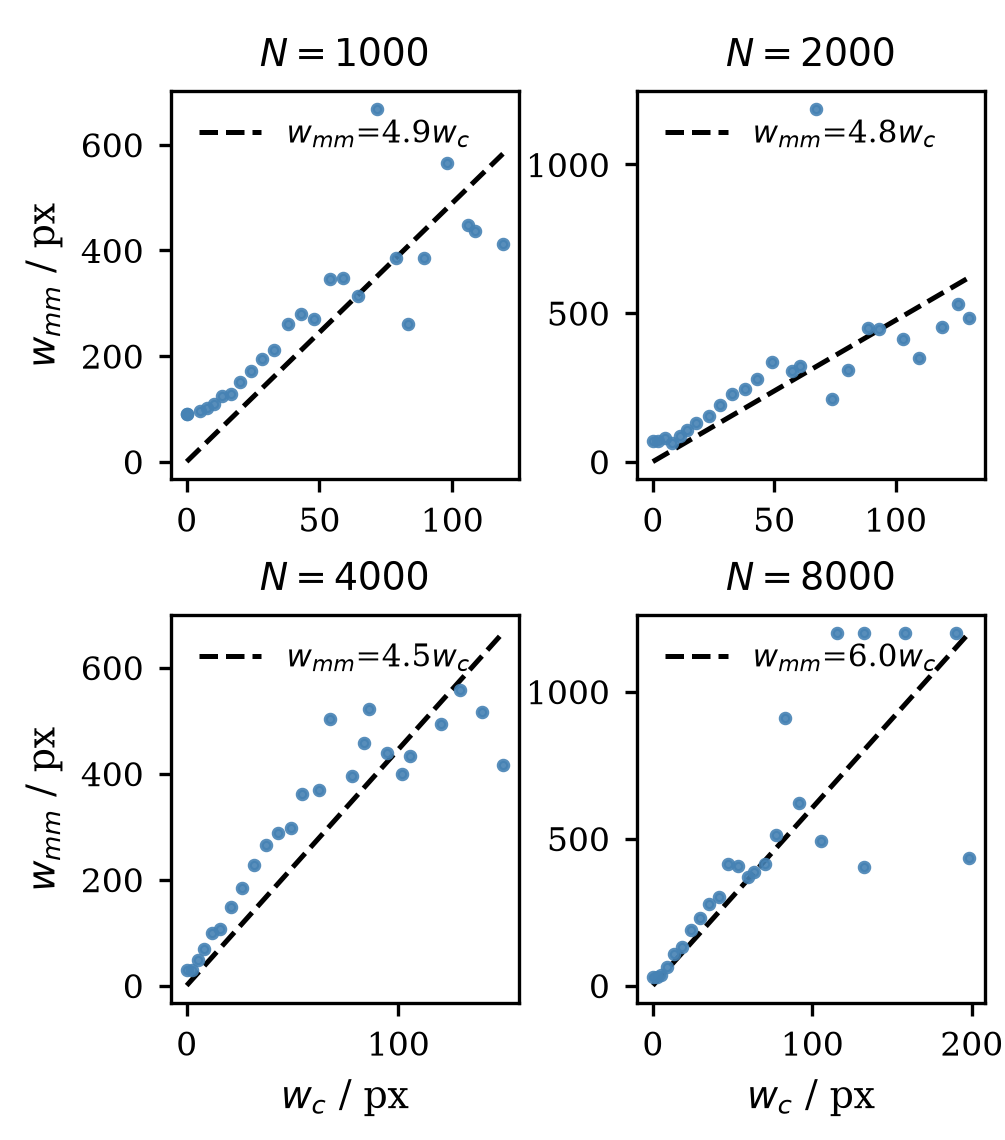}
    \caption{Inflection flock sizes, $w_{mm}$ versus cluster flock size, $w_c$. Remaining parameters: $L=1200\textrm{px}$, $v=1.5\textrm{px fr}^{-1}$, $P=10\textrm{px}$, $K=30$, $q=0.4\textrm{px}$, $\tau_{\max}=41\text{fr}$, 5 simulations. Linear fit forced through the origin also plotted.}\label{fig:flock_lambda}
\end{figure}

 These values of  $w_{mm}$ are related to the flock size, as shown in Figure~\ref{fig:flock_lambda}, where they are compared with the cluster size obtained by the adjacency method presented in the companion paper~\cite{continuum_ddm}.
 Figure~\ref{fig:flock_lambda} shows an approximately linear relationship between $w_c$ and $w_{mm}$ in the small $w_c$ regime, corresponding to smaller $R_i$. Larger $R_i$ result in a disagreement between $w_c$ and $w_{mm}$, this occurs above a cluster size of $\sim50\mathrm{px}$ for all particle numbers $N$ used. This occurs as large flocks begin to span the periodic system, and m$^2$DDM struggles to extract a meaningful flock size.

 This `machine learning-free' method is presented here to give an indication of the type of heatmap features the neural network is learning (here the window size of crossover), and show that a `by hand' method can give approximate flock sizes in limited regimes. Other heatmap features not explored fully here will encode different simulation parameters, for example the speed in Figure~\ref{fig:heats_vary_v} will manifest in vertical `cuts' of the heatmap.
 %The reflects the ultimate goal of this work, to demonstrate that

 It seems clear from this example of persistent walks and flocking that m$^2$DDM is a very  effective data-reduction tool to enable recovery of system parameters.

 Accurate recovery of system parameters in experimental systems will likely require a calibration of the output heatmaps to a reference. The machine learning approach presented in Section~\ref{sec:ML_results} presents as a natural way to enable calibration of the m$^2$DDM approach to a diverse range of physical systems by training a neural network on labelled data.

\begin{figure}[t!]
    \centering
    \includegraphics[width=1\linewidth]{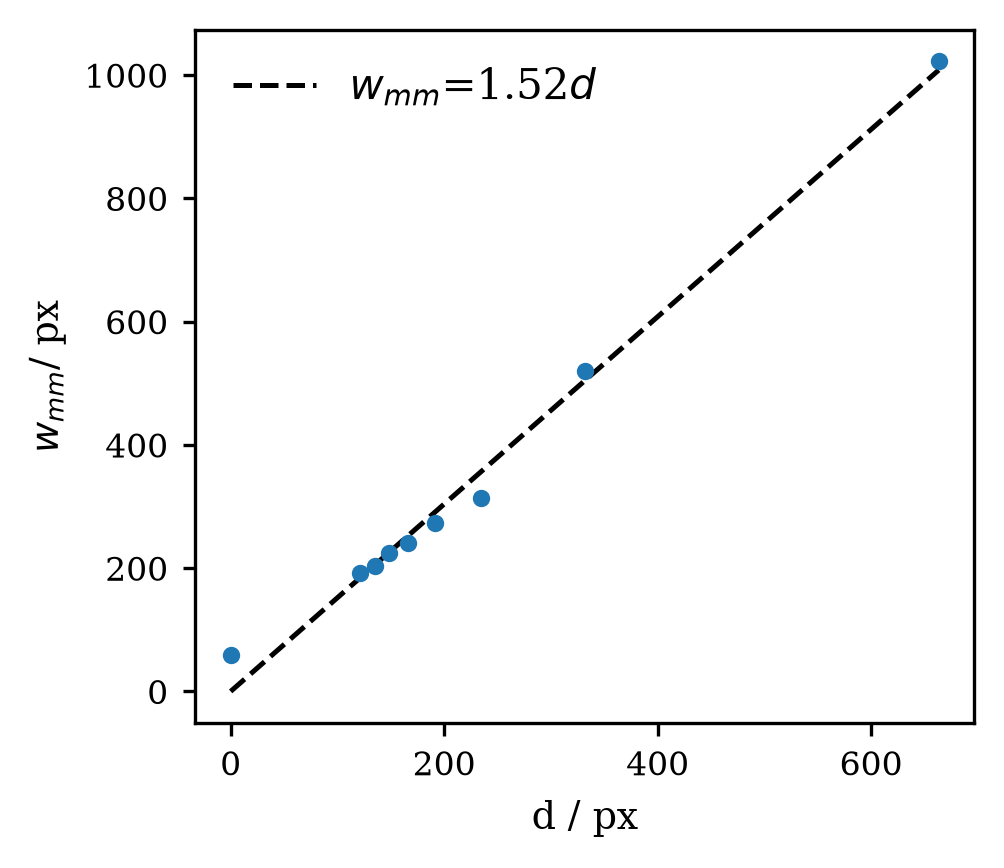}
    \caption{Recovery of circle diameter $d \textrm{ px}$ for circular flocks on an isotropic background. The background particles were prevented from entering flocks by reflecting offending particles across the flock centres. A linear fit forced through the origin is also plotted. Remaining simulation parameters: $L=1200\textrm{px}$, $v=1.5\textrm{px fr}^{-1}$, $K=30$, $q=0.4\textrm{px}$, $\tau_{\max}=41\textrm{fr}$, 5 simulations}
    \label{fig:circle_flock_size}
\end{figure}

\subsection{A check on fixed-sized circular flocks}

The inflection sigmoid approach was also tested for a different class of simulation. Namely a constant density simulation of fixed, circular flocks of diameter $d \textrm{ px}$ and an isotropic background of ballistic particles. Each simulation had a total of $N=8000$ particles, of which $N_{flock}=1920$ particles were divided into $num$ flocks of the same size. Flocks move ballistically at fixed speed $v$, and background particles each move at a fixed speed uniformly selected on the interval $[0,2v]$.  This was done for a range of $num$ to give a range of flock diameters. The resulting flock diameter recovery is shown in Figure~\ref{fig:circle_flock_size}.

We remark that extracting the coherence size (here, the disk radius) in the context of a constant density is quite remarkable. In systems where the coherent region is denser (such as the Vicsek flocks) the flock size is a simpler quantity  to extract, using density itself as a proxy.   But this section shows that the $H$ obtained by m$^2$DDM can a measure specific to spatio-temporal coherence in the dynamics.

\subsection{\label{sec:diff_flock_heats}Consideration of alternative flock heats}

The choice of what flock-heat to use as input to the  autoencoder  is not unique. Several metrics were investigated and their performance found to vary in different simulation regimes. In physical systems, it is expected that the spatio-temporal crossover scale (the `flock size' and `flock time') will be accompanied with a change in the character of the $\mathcal{A}$ distribution.

In its most general form, m$^2$DDM can be used to derive a `coherence scalar, $\mathcal{C}$' (here we use anisotropy $\mathcal{A}$) for each tile and episode. All the coherence scalars from tiles and episodes of the same size and duration are then collated to form a distribution. Each distribution is then used to take a `heat' e.g $H(w, T_{\mathrm{eps}})=f(\mathcal{C}(w, T_{\mathrm{eps}})$,  where $f$ can be the mean, standard deviation, skew, etc. The heatmaps then act as fingerprints of the simulation parameters, and can be used to train a neural network for parameter recovery, as was done here for $R_i$.

\section{Conclusions}
\label{sec:Conclusions}

%In the previous section,
%It was demonstrated that $m^2$DDM is capable of extracting useful information on parametres of interest in active matter, such as flock size.

This paper has   shown how to extend DDM for a full measure of spatio-temporal coherence. A  model system showing directed motility and flocking was chosen as an example that could be rapidly simulated under a range of parameters, to show the influence of each. It has been demonstrated that multi-multi-DDM, m$^2$DDM, reduces data drastically, to a two dimensional form $H$ function of tile size and episode length. We have shown that from $H$ it is possible to recover flock size on our specific example of simulated flocks, using either autoencoders on the full tile/episode output map $H$, or more specific features of that data.

This paper has developed and validated the approach in the context of simulated data (based on the background presented in the companion paper~\cite{continuum_ddm}); this approach should be a powerful and general way to carry out video analysis to extract spatio-temporal coherence in dynamical systems.

\subsection*{Code Availability}
The code used in this work is available on github: \url{https://github.com/Finn-Dawson/continuum_ddm_and_flock_multimulti.git}
\bibliography{references2}

\end{document}